# Two-Stage Local/Global Cholesky Grid Pruning for Tensor Hypercontraction

*Ruiyan Wang,*[1,2] *Andreas Erbs Hillers-Bendtsen,*[1,2] *and Todd J. Martínez*[1,2,*]

[1]Department of Chemistry and The PULSE Institute, Stanford University, Stanford, CA 94305, USA

[2]SLAC National Accelerator Laboratory, 2575 Sand Hill Road, Menlo Park, CA 94025, USA

**Corresponding Author: Todd J. Martínez (**Todd.Martinez@stanford.edu)

## ABSTRACT

Least-squares tensor hypercontraction (LS-THC) compactly approximates the two-electron repulsion integral (ERI) tensor by fully separating all four orbital indices, but its accuracy and cost depend critically on the real-space grid. The need for quadrature in density functional theory has led to numerous standardized molecular grids. Unfortunately, these are much denser than required by LS-THC. Cholesky-based pruning of a “parent” grid can identify redundant grid points to be removed, but direct application to dense molecular grids is computationally and memory intensive and poorly suited to efficient GPU execution. We introduce a two-stage local/global GPU strategy: a strictly greedy local stage prunes atom-centered grid blocks independently, and a panelized global stage then selects the final molecular grid from the locally retained points. Local pre-pruning lowers global-stage peak memory by about 30% and improves its robustness to panel size. We show that this pruning retains the accuracy of the parent grid. In cc-pVDZ glycine benchmarks, the protocol reduces the grid from roughly 1000 to about 300 points per atom while retaining chemical accuracy for restricted Hartree–Fock and second-order Møller–Plesset perturbation theory. Relative to the unpruned dense parent grid, pruning reduces total RHF and MP2 processing times by factors of up to 17x.

# 1 Introduction

Electron-repulsion integrals (ERIs) are a central computational challenge in many electronic-structure methods. They enter the Coulomb and exchange builds of Hartree–Fock and hybrid density functional theory (DFT), and correlated post-SCF methods contract them far more extensively. In an atomic-orbital (AO) basis, they form a four-index tensor whose size formally scales as $\mathcal{O}(N^4)$ with the number of AOs, making explicit storage impractical for large calculations. Modern algorithms therefore either recompute integrals as they are needed or replace the tensor by a lower-dimensional representation. The first route underlies integral-direct methods, which generate integral batches on the fly.[1, 2] The Cauchy–Schwarz screening criteria exploit the spatial locality of Gaussian AO-pair products to skip negligible batches, giving low- and linear-scaling Coulomb[3, 4] and exchange[5-7] algorithms. Evaluating many batches concurrently on graphics processing units (GPUs) lowers the remaining prefactor,[8-10] but the surviving batches must be regenerated and contracted on every pass, which can remain costly for large basis sets and for methods with many ERI-like contractions.

The second route exploits low-rank structure in the ERI tensor. Density fitting (DF), also known as the resolution of the identity,[11-13] and Cholesky decomposition[14, 15] both approximate the four-index tensor by contractions over auxiliary three-index quantities. These factorizations reduce storage and accelerate many contractions, but the AO indices remain coupled as pair indices. As a result, exchange-like contractions retain the formal $\mathcal{O}(N^4)$ scaling, and the three-center intermediates themselves can become a memory constraint. Pseudospectral methods[16, 17] decouple one pair of AO indices and reduce the formal scaling of exchange-like terms to $\mathcal{O}(N^3)$,[18] but they require large grids to control aliasing[19, 20] and preserve integral symmetries.[21, 22]

Tensor hypercontraction (THC) takes the low-rank idea further by separating all four AO indices into a product of two types of matrix factors.[23-25] In the grid-based, least-squares variant (LS-THC),[24] the first type collects the AOs evaluated on a real-space grid (the collocation matrices, $X$), and the second is the central matrix, $Z$, obtained by a least-squares fit to the ERIs. This construction enables lower-scaling formulations of second-order Møller–Plesset perturbation theory (MP2),[26-29] complete active space second-order perturbation theory (CASPT2),[30, 31] and coupled-cluster (CC) methods,[32-35] but its accuracy and efficiency hinge on the grid. Too few points, or poorly chosen ones, make the fit inaccurate. Too many make the THC metric, the overlap matrix of AO-pair collocation vectors on the grid, ill-conditioned and the $Z$ matrix expensive to solve and store. The cost of constructing $Z$ has been identified as a dominant setup component in earlier LS-THC implementations[26] and motivated a local-THC approximation that partitions the fit into spatial blocks.[27] The construction cost also depends on the fitting target: a least-squares fit to the exact four-center ERIs scales formally as $\mathcal{O}(N^5)$ with system size,[36] fitting to a DF representation, as used here, reduces this to $\mathcal{O}(N^4)$,[24] and more approximate two-center constructions in an auxiliary basis can further reduce this cost to $\mathcal{O}(N^3)$.[37, 38] Because the grid dimension controls the conditioning of the fit and the cost of both THC construction and downstream contractions, the grid selection is the central practical bottleneck in LS-THC, and the focus of this work.

Early LS-THC work introduced discrete-variable-representation (DVR) grids tailored to the THC representation,[39] and later work optimized compact atom-centered radial DVR (R-DVR) grids for LS-THC-MP2.[40] These grids are effective for their intended applications, but each must be optimized for every element and basis-set combination. Moreover, accuracy established for correlation-energy calculations does not automatically transfer to self-consistent methods, where ERI fitting errors enter the much larger mean-field Coulomb and exchange contributions and can feed back through orbital optimization. A complementary strategy is therefore to begin from a sufficiently dense, broadly applicable parent grid and select only the points needed to represent the AO-pair space. DFT provides well-established, dense molecular quadrature grids designed to integrate the rapidly varying exchange–correlation functional.[41, 42] LS-THC does not require grids of that density,[24] so the task becomes selecting or reweighting the points most important for representing orbital-pair products.

From the LS-THC perspective, interpolative separable density fitting (ISDF)[43] provides a point-selection strategy for choosing representative real-space points from the AO-pair product space. The original formulation used randomized QR with column pivoting on a compressed pair-density collocation matrix,[43, 44] while later variants applied centroidal Voronoi tessellation[44, 45] and K-means clustering.[46, 47] The algebraic point-selection viewpoint is closely related to subsequent pivoted Cholesky pruning of the THC metric, which selects a subset of parent-grid points using the AO-pair collocation information already present in the LS-THC fit.[48, 49] This procedure is distinct from Cholesky decomposition of the ERI tensor itself.[15] Recent block tensor decomposition work combines Hilbert ordering with repeated blockwise pivoted Cholesky to generate interpolation grids within a dual-grid THC construction.[50] Another approach uses non-negative least squares (NNLS) to reweight a parent grid, removing points by assigning zero weights.[51] NNLS can improve quadrature and ERI accuracy at comparable grid size, but its iterative solves can become costly for large candidate grids. Concurrent work by Paulicks and Tölle benchmarks these construction strategies across molecular and basis-set test sets, including Cholesky pruning of dense Becke-type parent grids with Accelerated-RPCholesky and lazy metric evaluation.[52]

Efficient realization on a dense grid, however, is constrained by both memory and compute. The parent grid is large by construction, and the metric grows quadratically in the number of candidate points, so it cannot be stored in full. Strictly greedy pivoting requires a global residual update after every accepted point. Both constraints are sharper on a GPU, where device memory is limited and efficient execution favors larger batched operations. Processing several tentative pivots in panels improves GPU throughput but makes the selection sensitive to redundancy among the candidates. Folkestad et al. introduced a partitioned Cholesky decomposition of ERI matrices in which independent block decompositions generate a reduced candidate basis for a subsequent global decomposition.[53] We adapt that local-to-global organization to grid-point selection in a GPU-based LS-THC implementation, using the metric-pruning criterion of Matthews as the selection rule.[49] A strictly greedy local Cholesky stage prunes atom-centered grid blocks independently, which is inexpensive because the blocks are bounded in size. This stage removes redundancy within the atom-centered blocks, which lowers the peak memory of the global stage and improves its robustness to panel size. A panelized global Cholesky stage then selects the final grid from the locally retained points. The sufficiently pruned metric is smaller and well-conditioned that $Z$ can be obtained from a direct linear solve rather than a pseudoinverse.[29]

Below, we define the DF-based LS-THC fit and the local/global Cholesky pruning protocol. We first establish what Cholesky selection achieves on a dense parent grid: a single threshold compresses the grid three- to fourfold while retaining the accuracy in reconstructed ERIs, and the same threshold holds across the basis sets tested without reoptimization. We then show that adding the local stage leaves the final grid size and reconstructed-ERI accuracy nearly unchanged while lowering the peak memory of the global stage and making it insensitive to panel size over the range tested. In end-to-end RHF and MP2 benchmarks, the resulting grids achieve near-DF accuracy with smaller errors than the optimized R-DVR grids, while markedly reducing cost relative to the corresponding unpruned dense-grid THC calculations.

## 2 Background: Tensor hypercontraction fitted to DF integrals

Notational conventions outlined in Table **1** are used in the following sections unless otherwise specified.

**Table 1.** Notation used in this paper.

| Indices | |
| --- | --- |
| $\mu, \nu, \lambda, \sigma$ | Atomic orbital index |
| $p, q, r, s$ | General molecular orbital index |
| $i, j, k, l$ | Occupied (core, closed) molecular orbital index |
| $A, B, C, D$ | Auxiliary basis function index |
| $P, Q, R, S$ | THC grid point index |

The central object approximated in this work is the AO ERI tensor

$$(\mu\nu|\lambda\sigma) = \iint \frac{\phi_\mu(\mathbf{r}_1)\phi_\nu(\mathbf{r}_1)\phi_\lambda(\mathbf{r}_2)\phi_\sigma(\mathbf{r}_2)}{r_{12}} \, \mathrm{d}\mathbf{r}_1 \mathrm{d}\mathbf{r}_2 \tag{1}$$

THC rank-reduces this tensor by representing each pair product on a real-space grid and coupling pairs of grid points through a central matrix

$$(\mu\nu|\lambda\sigma) \approx (\mu\nu|\lambda\sigma)_{\mathrm{THC}} = \sum_{PQ} X_\mu^P X_\nu^P Z^{PQ} X_\lambda^Q X_\sigma^Q \tag{2}$$

In the grid-based LS-THC formulation, $P, Q$ index THC grid points $\mathbf{r}_P$, $X_\mu^P \equiv w_P^{1/4} \phi_\mu(\mathbf{r}_P)$ is the AO collocation matrix evaluated and reweighted on the THC grid, with grid points indexing its rows and AOs its columns. Quadrature weights $w_P$ are absorbed into the collocation matrix through an internal rescaling of $X$, so $X_\mu^P X_\nu^P$ reflects the weighted AO-pair density on the grid. $Z^{PQ}$ is the THC central matrix and here is fitted to a DF integral approximation rather than directly to exact four-center ERIs. DF writes each ERI as an inner product of the three-center tensors, $B$, over the orthogonalized auxiliary index:

$$(\mu\nu|\lambda\sigma)_{\mathrm{DF}} = \sum_{A} B_{\mu\nu}^{A} B_{\lambda\sigma}^{A}. \tag{3}$$

The THC fit approximates these DF AO-pair vectors in a smaller grid-based AO-pair basis. We define the joint collocation factor

$$X_{\mu\nu}^{P} = X_{\mu}^{P} X_{\nu}^{P}. \tag{4}$$

For each auxiliary index $A$, we seek coefficients $Y^{PA}$ such that

$$B_{\mu\nu}^{A} \approx \sum_{P} X_{\mu\nu}^{P} Y^{PA}. \tag{5}$$

In matrix language, this is a least-squares fit of the DF three-center tensor $B$ in the column space of the joint collocation matrix $X_{\mu\nu}^{P}$. The corresponding least-squares problem is

$$\min_{Y} \frac{1}{2} \sum_{\mu\nu A} \left( B_{\mu\nu}^{A} - \sum_{P} X_{\mu\nu}^{P} Y^{PA} \right)^{2}. \tag{6}$$

The normal equations for this fit involve two quantities. The first is the grid-pair metric,

$$S^{PQ} = \sum_{\mu\nu} X_{\mu\nu}^{P} X_{\mu\nu}^{Q} = \sum_{\mu\nu} X_{\mu}^{P} X_{\nu}^{P} X_{\mu}^{Q} X_{\nu}^{Q} = \left[ (XX^{\mathrm{T}}) \odot (XX^{\mathrm{T}}) \right]_{PQ}, \tag{7}$$

which measures the overlap between joint collocation vectors at grid points $P$ and $Q$. Here, $XX^{T}$ is the Gram matrix of the grid points in AO-collocation space, and $\odot$ denotes the elementwise (Hadamard) product. This form allows columns of $S$to be constructed on demand from $X$rather than storing the full metric.

The second is the projection of the DF three-center tensor onto the same grid-pair basis,

$$E^{PA} = \sum_{\mu\nu} X_{\mu\nu}^{P} B_{\mu\nu}^{A}. \tag{8}$$

The least-squares coefficients, $Y$, are obtained by solving

$$\sum_{Q} S^{PQ} Y^{QA} = E^{PA} \tag{9}$$

which is the normal equation of the least-squares problem in Equation 6. In principle, the same fit could be obtained by applying QR or singular-value decomposition directly to the joint collocation matrix, which is better conditioned than forming the normal equations. In practice, this direct route is not suitable for the present implementation because the full matrix $X_{\mu\nu}^{P}$ has dimensions $N_{\mathrm{AO}}^{2} \times N_{\mathrm{pt}}$ and is never formed explicitly. Instead, the grid-space quantities $S = X_{\mathrm{pair}}^{\mathrm{T}} X_{\mathrm{pair}}$ and $E = X_{\mathrm{pair}}^{\mathrm{T}} B$ are accumulated by tiled contractions over AO pairs, grid points, and auxiliary functions. The same metric $S$ is also required for Cholesky grid pruning, making the normal-equation form the natural representation for this implementation. Substituting the fitted form of $B$ into the DF ERI expression gives

$$(\mu\nu|\lambda\sigma)_{\mathrm{DF}} \approx \sum_{A} \left( \sum_{P} X_{\mu\nu}^{P} Y^{PA} \right) \left( \sum_{Q} X_{\lambda\sigma}^{Q} Y^{QA} \right) = \sum_{PQ} X_{\mu\nu}^{P} \left( \sum_{A} Y^{PA} Y^{QA} \right) X_{\lambda\sigma}^{Q}. \tag{10}$$

This has exactly the THC form in Equation 2 if the central matrix is defined as

$$Z^{PQ} = \sum_{A} Y^{PA} Y^{QA}. \tag{11}$$

Thus, DF first represents the ERI tensor as an inner product over orthogonalized auxiliary-basis vectors $B_{\mu\nu}^{A}$, while THC then further compresses those DF vectors into the grid-based, joint collocation basis $X_{\mu\nu}^{P}$, with a central matrix $Z^{PQ}$ that couples pairs of THC grid points. The joint collocation factor is only used to construct and fit the THC representation, but it is not stored or used as an explicit AO-pair object in downstream contractions. Once $Z^{PQ}$ has been fitted, the final THC ERI expression (Equation 2) separates the AO indices into one-index collocation factors. Because the fitting target is the DF three-center tensor, recovered-ERI errors below are reported relative to the corresponding DF integral representation.

# 3 Dense-grid pruning for LS-THC construction

We now describe how dense parent grids are pruned and used to construct the DF-fitted LS-THC representation. First, a metric-based Cholesky criterion selects nonredundant grid points according to their contribution to the AO-pair metric. Next, a two-stage local/global implementation makes this criterion practical for the final LS-THC fit with dense DFT parent grids.

## *3.1 Metric-based Cholesky pruning*

The parent THC grid is generated from the dense atom-centered molecular quadrature grids used for DFT integrations in TeraChem.[54] Details of the parent-grid construction are given in the Supporting Information (Section **S4.1**). These dense grids provide broad spatial coverage and avoid basis-specific THC grid optimization, but they contain many nearby points with nearly redundant AO-pair information.

The point-selection criterion follows the Cholesky-pruning approach of Matthews, where pivoted Cholesky decomposition of the grid-pair metric $S$ is used as a grid-point selection procedure.[49] Here we apply the same metric-pruning principle to $S$ defined in Equation 7. The metric element $S^{PQ}$ is the overlap between the implicit joint-collocation columns $X_{\mu\nu}^{P}$ and $X_{\mu\nu}^{Q}$ (introduced in Equation 4). The diagonal element, $S^{PP}$, therefore measures the self-contribution of grid point, $P$, to the metric, while the off-diagonal elements describe how that contribution overlaps with those from other grid points.

In pivoted Cholesky pruning, the residual diagonal is initialized as $d_P = S^{PP}$, and each pivot corresponds to the candidate point with the largest remaining residual contribution after projection onto the previously selected pivots. Pivot selection stops when the largest remaining residual diagonal is at or below

$$\tau = \epsilon_{\text{prune}}^{2} \max_{P} S^{PP} \tag{12}$$

The retained pivots then define the pruned subset of parent-grid points. The parent-grid weights are carried over unchanged for the retained points. Because the weights enter only through the rescaling of $X$, the least-squares fit absorbs the weighting: the coefficients, $Y$, adjust to the weighted collocation vectors supplied, so the accuracy of the representation does not depend on the final weights forming an accurate quadrature rule.

A strictly greedy, single-pass global Cholesky pruning of the dense parent grid is conceptually simple but memory- and compute-intensive for dense grids and large systems. Because storing the full dense parent-grid metric $S$ is prohibitively expensive, we construct only the required metric columns or panels on demand from $X$ using the Hadamard form in Equation 7. A strictly greedy implementation selects one pivot at a time and updates the residual diagonal after every accepted pivot. This is robust but inefficient on GPUs because each pivot requires a separate column update. To improve GPU efficiency, we use a panelized global variant that batches the selection and processing of several tentative pivots. Because each tentative panel is selected from a single snapshot of the global residual diagonal, candidates outside the panel are not reconsidered until the next global iteration, so large panels can become sensitive to redundancy in the candidate grid.

## *3.2 Two-stage local/global Cholesky pruning for dense parent grids*

To reduce peak device memory and retain the GPU efficiency of the panelized approach, we adopt the two-stage local/global pruning procedure summarized in Figure **1**. This local-to-global structure is analogous to the partitioned Cholesky decomposition of ERI matrices.[53] The dense molecular parent grid is constructed from atom-centered grid blocks $\{\mathcal{P}_A\}$. Strictly greedy pivoted-Cholesky pruning is applied independently within each block, producing a reduced set of local candidates. Because the atom-centered blocks are pruned independently and remain bounded in grid size, the local stage has modest memory requirements and is inexpensive over the systems tested.

Local pruning does not test redundancy between different atom-centered blocks and therefore does not define the final grid. The locally retained points are collected and passed to the global panelized stage, which applies a common residual criterion to all remaining candidates.

In each global iteration, up to $b$ tentative pivots $\Pi$ are selected from the current residual diagonal. Their metric columns are constructed and corrected against the matrix $L$ of the $N_{\mathrm{chol}}$ previously accepted Cholesky columns,

$$W_{:,\Pi} = S_{:,\Pi} - L\left(L_{\Pi,:}\right)^T \tag{13}$$

Cholesky factorization of $W_{\Pi,\Pi}$ accepts a leading independent subset of $\tilde{m} \leq b$ pivots. The corresponding new columns are appended to $L$, the residual diagonal is updated, and the saved residuals of rejected tentative pivots are restored. The process continues until the largest residual is at or below the threshold in Equation 12. Separate values of $\epsilon_{\text{prune}}$ can be used for the local and global stages, denoted $\epsilon_{\text{local}}$ and $\epsilon_{\text{global}}$. Local pre-pruning reduces the likelihood that a tentative panel contains several nearly dependent points.

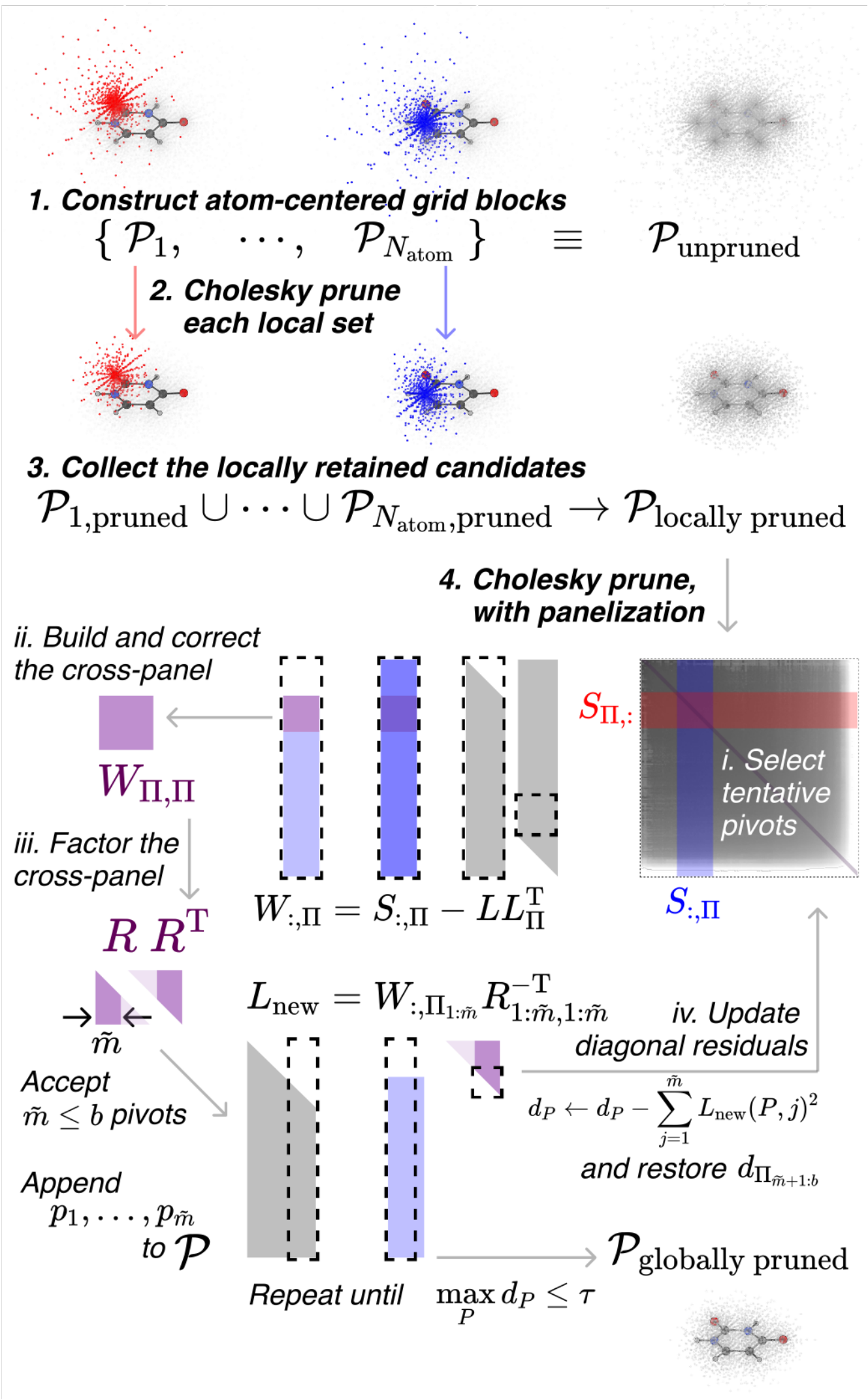

**Figure 1.** The molecular parent grid is constructed from atom-centered grid blocks, which are pruned independently using strictly greedy local Cholesky selection. The locally retained points form the candidate set for panelized global pruning. In each global iteration, up to $b$ tentative pivots are selected from one residual snapshot, their metric panel is corrected against the previously accepted Cholesky columns, and a leading independent subset is accepted. The residual diagonal is then updated and rejected tentative pivots are restored. The cycle continues until the pruning threshold is reached.

The main memory cost in the global pruning stage is the storage of previously accepted Cholesky columns, which scales approximately as $N_{\text{cand}}N_{\text{chol}}$, where $N_{\text{cand}}$ is the number of candidate grid points entering the global stage and $N_{\text{chol}}$ is the number of accepted pivots. Local pre-pruning reduces $N_{\text{cand}}$, lowering both the Cholesky-history storage and the associated panel-correction workspace. Because the residual diagonal decreases monotonically, candidates whose residual is no larger than the threshold can additionally be dropped from the working set and the corresponding rows of $L$ compacted.[53] This lowers the prefactor without changing the scaling. The calculations reported here did not use it. The Supporting Information gives pseudocode for the two-stage pruning algorithm (Section **S2.1**, Algorithm **S1**) together with the working-set screening and other low-level implementation choices (Section **S2.2**).

Once the final grid has been selected, the grid-pair metric $S$ and projected three-center tensor $E$ are constructed. Although the accepted global Cholesky factor could in principle be retained and reused to solve the metric equations on the final pivot set, as exploited in Cholesky-based LS-THC implementations,[49, 52] we instead release the pruning state and reconstruct the retained metric, keeping the grid selection and LS-THC fitting decoupled. At the retained dimension, the metric is inexpensive to reconstruct, and this choice avoids the memory cost of retaining an additional retained-grid Cholesky factor through the subsequent fitting steps.

The central THC matrix is then obtained from the normal-equation form in Equations 9 and 11. An unpruned metric retains enough near-linear dependence that Z must be constructed from an eigendecomposition-based pseudoinverse rather than a direct solve. This was already the case for the compact R-DVR grids used in earlier TeraChem THC implementations,[26, 27] and it holds more strongly for the dense parent grids here, where the pseudoinverse is formed on the GPU when device memory permits. For dense grids pruned at the production threshold, we instead solve $SY = E$ using GPU-resident LU-based dense linear algebra and form $Z = YY^T$. Comparisons with QR and pseudoinverse solutions are reported in the Supporting Information (Section **S6**).

# 4 Computational details

All calculations were performed with a development version of TeraChem.[8, 54-56] Recovered-ERI benchmarks compare the four-center integrals reconstructed from the fitted THC factors via Equation 2 against the corresponding DF reference integrals of Equation 3. These recovered ERIs were calculated with a lightweight Python interface, `libterachem.py`.[57] Unless otherwise stated, all timing benchmarks reported in this work were performed on a single NVIDIA H100 80 GB GPU hosted by a dual-socket Intel Xeon Gold 5415+ node with 16 physical CPU cores and 32 hardware threads. Because the local pre-pruning step is currently performed on the CPU, reported THC initialization timings include both CPU local pruning and GPU global pruning, metric construction, and $Z$-matrix construction.

Throughout the text, figures, and tables, basis-set pairs are denoted as `AO basis`/`auxiliary basis`. For example, `cc-pVDZ`/`cc-pVDZ-RIFIT` denotes the cc-pVDZ AO basis[58] together with the corresponding RIFIT auxiliary basis. All calculations used Cartesian Gaussian basis functions as implemented in TeraChem. Weigend density-fitting auxiliary basis sets were used for both DF and THC integral construction.[12, 59]

Two parent-grid families were considered. The first is an atom-centered R-DVR grid,[39] originally optimized for MP2 calculations with THC tensors.[40] The representative R-DVR grid used in the main text is denoted `cc-pVTZ-RDVR3`, which contains approximately 200 grid points per atom before any additional pruning. The second is a DFT-type quadrature grid (Section **S4**), denoted `dftgrid 0`, containing approximately 1000 grid points per atom after the standard radial and weight screening and before THC-specific Cholesky pruning.

All RHF calculations use a density-difference (dSCF) ansatz.[37, 60] From the density at the superposition-of-atomic-densities guess, a reference Fock matrix is built once with exact four-center integrals evaluated integral-direct, and subsequent iterations apply the approximate ERI engine, DF or THC, to the difference between the current and reference density. THC-RHF and DF-RHF below thus refer to THC-dSCF/RHF and DF-dSCF/RHF. Production THC calculations used the `dftgrid 0` parent grid followed by the two-stage Cholesky pruning procedure described in Section 3.

Apparent scaling exponents for timing benchmarks were obtained from least-squares fits to the power-law form $t = CN_{\mathrm{AO}}^{\alpha}$, where $t$ is the measured wall time, $N_{\mathrm{AO}}$ is the number of AO basis functions, and $\alpha$ is the fitted empirical scaling exponent. These fitted exponents are intended only as empirical apparent scalings over the finite glycine oligomer series, $(\mathrm{gly})_1$ to $(\mathrm{gly})_{18}$ (10 to 129 atoms), considered here.

# 5 Results and discussion

Thresholds and panel size are fixed once, on alanine and on a single glycine oligomer (Sections 5.1 to 5.3), and then applied unchanged to the full oligomer series (Sections 5.4 to 5.6). The unpruned dense-grid representation remains fully GPU-resident only for $(\mathrm{gly})_1$ through $(\mathrm{gly})_4$ on the hardware used here, so every paired ratio quoted below refers to those four systems.

## *5.1 Global and local pruning threshold calibration*

Accuracy is first quantified by the recovered-ERI root mean square deviation (RMSD) of the THC-reconstructed AO ERIs from the DF reference,

$$\mathrm{RMSD}_{\mathrm{ERI}} = \left\{ \frac{1}{N_{\mathrm{AO}}^4} \sum_{\mu\nu,\lambda\sigma} \left[ (\mu\nu|\lambda\sigma)_{\mathrm{THC}} - (\mu\nu|\lambda\sigma)_{\mathrm{DF}} \right]^2 \right\}^{1/2} \tag{14}$$

Tight global thresholds keep the RMSD near the unpruned dense-grid value while reducing the final grid from approximately 1000 points per atom to about 300 points per atom (Figure **2**). As $\epsilon_{\mathrm{global}}$ is loosened further, the final grid becomes less dense and the RMSD eventually increases, indicating that the final grid no longer spans the AO-pair collocation space with the same accuracy.

The local threshold determines the size and composition of the candidate set passed to the global Cholesky step. Choosing $\epsilon_{\mathrm{local}} < \epsilon_{\mathrm{global}}$ gives a conservative local filter, whereas $\epsilon_{\mathrm{local}} > \epsilon_{\mathrm{global}}$ removes more points before the global selection. The production choice $\epsilon_{\mathrm{local}} = \epsilon_{\mathrm{global}}$ closely follows the conservative local threshold in both RMSD and final grid size. In contrast, the much looser choice $\epsilon_{\mathrm{local}} = 100\epsilon_{\mathrm{global}}$ degrades the recovered-ERI accuracy earlier as the global threshold is loosened, indicating that sufficiently aggressive local filtering removes candidate-space information that the subsequent global step cannot fully recover.

The local stage cannot replace the global one. At matched final grid density, local-only pruning gives recovered-ERI errors one to two orders of magnitude larger than globally pruned grids, and for tightly pruned local-only grids the LU and QR metric solves fail to reproduce the pseudoinverse reference, indicating unresolved inter-block redundancy. We therefore use $\epsilon_{\mathrm{local}} = \epsilon_{\mathrm{global}} = 10^{-6}$ throughout. Local pre-pruning changes the individual pivot set relative to global-only pruning, but the final grid size and recovered-ERI accuracy are nearly unchanged at this setting, and using one threshold avoids an extra user-controlled parameter. Detailed ratio scans at fixed $\epsilon_{\text{global}} = 10^{-6}$, the local-only pruning tests, and point-set overlap diagnostics are given in Section **S3**.

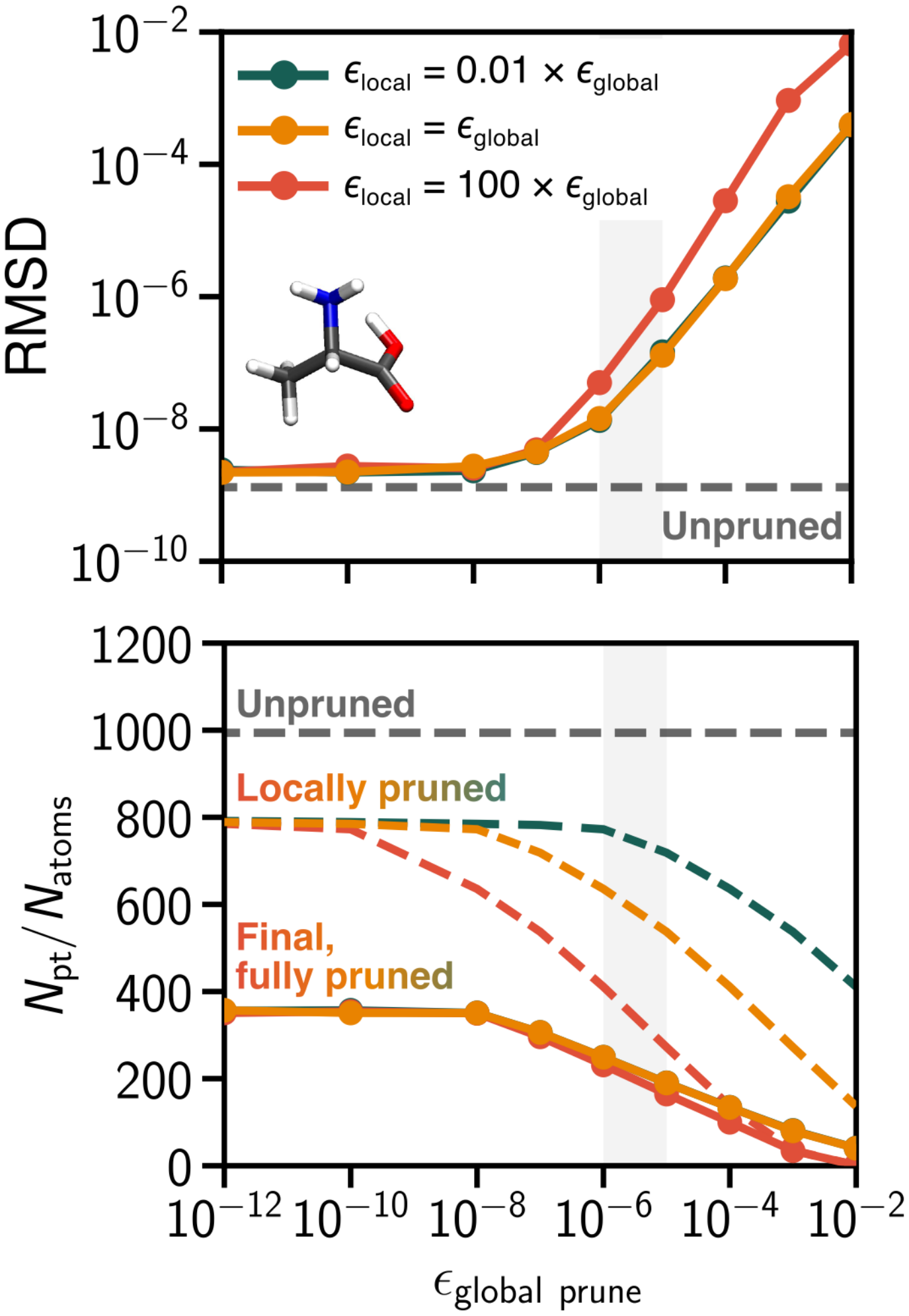

**Figure 2.** Calibration of local and global Cholesky pruning thresholds for alanine with the `dftgrid 0` parent grid and cc-pVDZ/cc-pVDZ-RIFIT basis pair. Top: recovered-ERI RMSD relative to the DF reference as a function of the global pruning threshold $\epsilon_{\text{global}}$ for three representative local-threshold choices. Bottom: final grid density as a function of $\epsilon_{\text{global}}$. Solid colored curves show the final grid, while dashed colored curves show the locally pre-pruned candidate grid before the global pruning step. The gray dashed line indicates the unpruned dense parent grid. The gray band marks the practical threshold range $10^{-6} \leq \epsilon_{\text{global}} \leq 10^{-5}$.

## **5.2** *Basis-set dependence of the pruning protocol*

The same local/global threshold remains accurate across AO basis sets without re-optimizing the grid. Applying the same parent-grid family and two-stage pruning to several AO/auxiliary basis-set pairs gives the same qualitative threshold dependence in every case (Figure **3**): tight thresholds keep the recovered-ERI RMSD close to the unpruned reference, and the error increases only when $\epsilon_{\text{global}}$ is loosened greatly beyond the default threshold of $10^{-6}$.

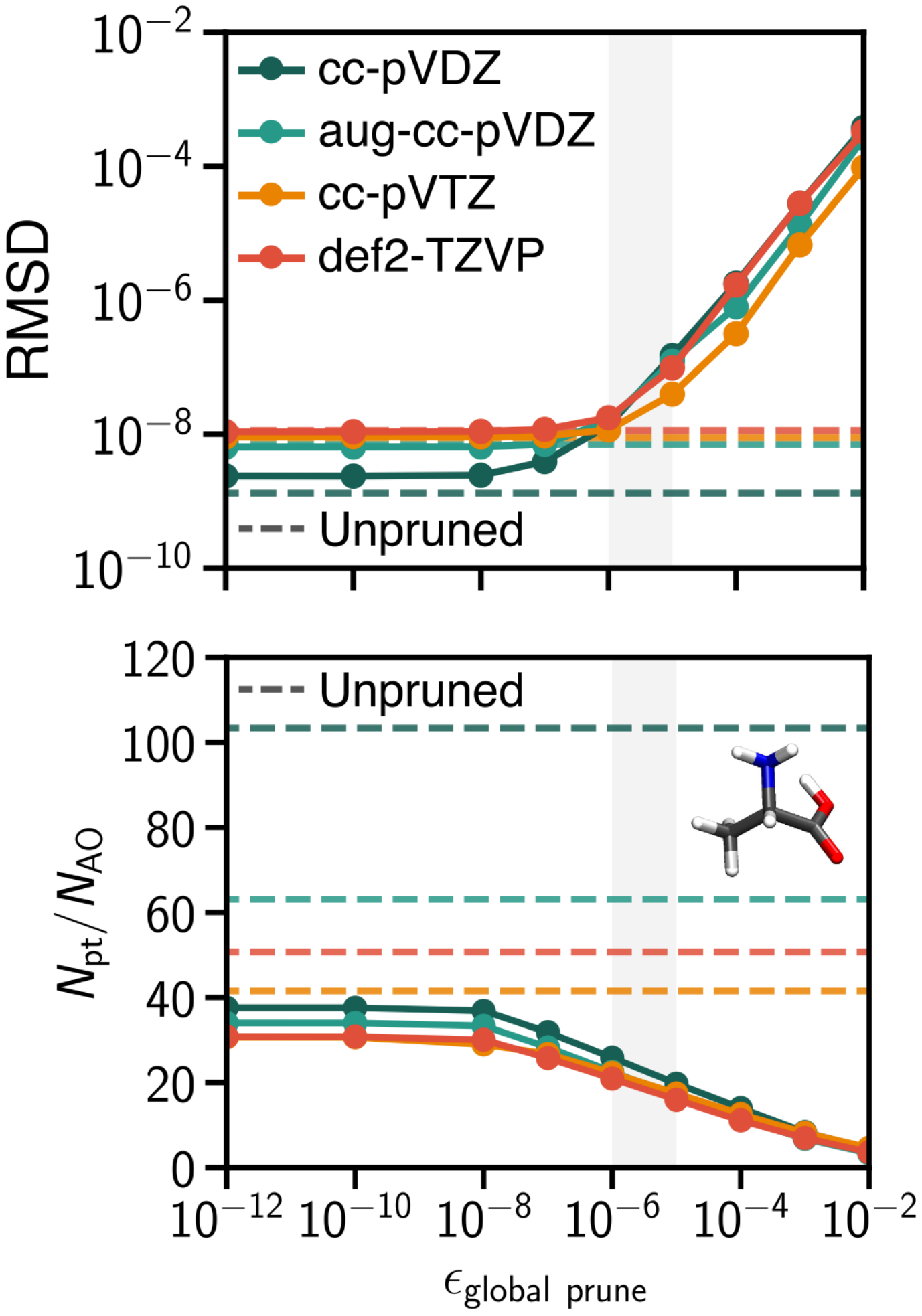

**Figure 3.** Basis-set dependence of the dense-grid two-stage Cholesky pruning protocol across AO basis sets for alanine with the `dftgrid 0` parent grid. Top: recovered-ERI RMSD relative to the DF reference as a function of the global pruning threshold $\epsilon_{\text{global}}$. Bottom: final grid size per AO basis function as a function of $\epsilon_{\text{global}}$. Dashed horizontal lines indicate the corresponding unpruned dense-grid values. The gray band marks the practical threshold range $10^{-6} \leq \epsilon_{\text{global}} \leq 10^{-5}$.

The final grid size also adapts systematically to the AO basis. When normalized by the number of AO basis functions, the final grids fall in a similar range for the tested basis sets, showing that the Cholesky threshold responds to the effective rank of the AO-pair collocation space. Thus, the dense DFT parent grid combined with Cholesky pruning provides a single workflow that does not require basis-specific parent-grid re-optimization for the tested basis-set pairs.

We do not expect a fixed parent grid to remain optimal for arbitrarily large AO bases or for all elements without further testing. However, for the system and basis sets tested here, increasing the density of the DFT parent grid beyond `dftgrid 0` did not appreciably reduce the recovered-ERI RMSD at the production threshold (Supporting Information, Section **S4.2**). The similar behavior across basis sets supports treating `dftgrid 0` as a sufficient parent grid for the tested systems. Over the accuracy range where both were tested, NNLS reweighting of the same parent grids reaches a given recovered-ERI RMSD with fewer retained points than Cholesky pruning (Section S5). Cholesky selection requires only metric columns generated from the collocation matrix, which is simpler to integrate into the GPU-resident construction used here.

### *5.3 Panel-size robustness and cost*

Panelizing the global Cholesky stage improves GPU efficiency, but robust use of large panels requires local pre-pruning. Figure **4** shows the effect of the global panel size for an oligomer with 9 glycine units. For small and moderate panel sizes below 32, global-only pruning and the local/global protocol give similar RHF energy errors relative to DF. At larger panel sizes, however, the global-only calculation becomes more sensitive to panel size, with nonmonotonic fluctuations in the final grid and a corresponding increase in the energy error. Additional tests with explicit within-panel repivoting substantially delay, but do not completely remove, the sensitivity at extremely large panel sizes (Supporting Information, Figure **S1**). In contrast, the local/global protocol keeps both the final grid size and the RHF error nearly unchanged over the full panel-size range.

The timing results show the expected tradeoff. Increasing the panel size reduces the cost of the global pruning step for both protocols, with little additional benefit beyond $b = 128$. The local/global protocol adds the cost of local pre-pruning and is not always faster at a fixed panel size, but it makes the global pruning less sensitive to panel size and lowers its peak-memory requirement. For this test, the estimated peak memory is reduced from 9.7 GiB for global-only pruning to 6.9 GiB for the local/global protocol. Based on this balance between panel-size robustness, pruning time, and memory use, unless otherwise stated, we use $b = 128$ for the production dense-grid protocol, where local pruning takes about 30% of total pruning time.

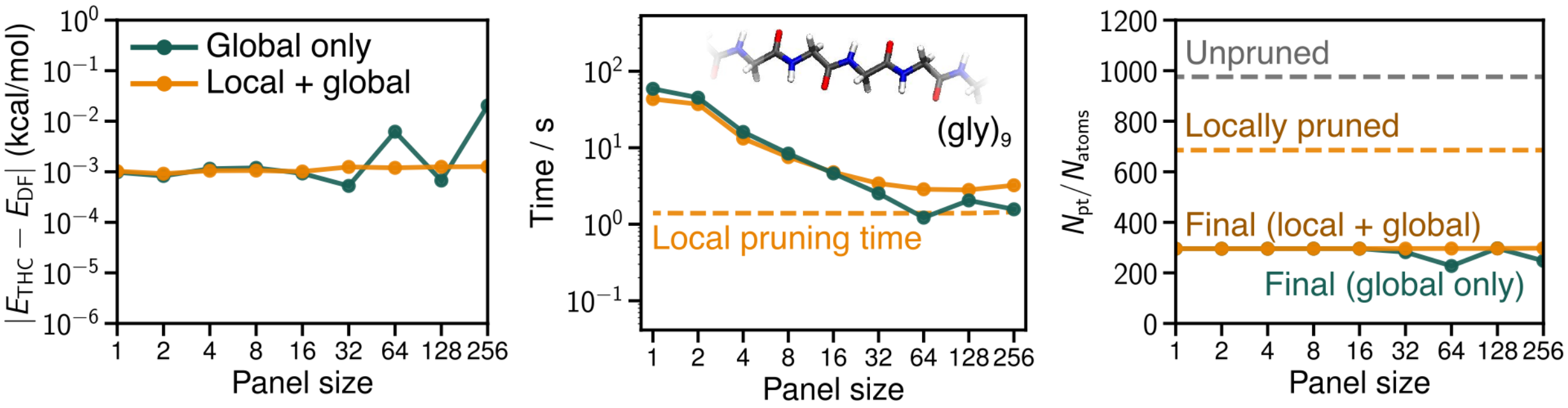

**Figure 4.** Effect of global Cholesky panel size on pruning robustness and cost for $(\text{gly})_9$ in the cc-pVDZ/cc-pVDZ-RIFIT basis (66 atoms, 700 AO basis functions), with $\epsilon_{\text{local}} = \epsilon_{\text{global}} = 10^{-6}$ where applicable. Left: THC total-energy error relative to the DF reference as a function of panel size. Middle: pruning wall time. The dashed orange line shows the local pre-pruning cost alone. Right: final grid density. Dashed horizontal lines indicate the unpruned dense parent grid and the locally retained candidate grid before global pruning.

For the remaining benchmarks, we therefore use the following production protocol: dense `dftgrid 0` parent grid, $\epsilon_{\text{global}} = \epsilon_{\text{local}} = 10^{-6}$, local strictly greedy pruning followed by global panelized Cholesky pruning with $b = 128$, and GPU LU-based $Z$-matrix construction.

### 5.4 *Initialization scaling and memory*

Two-stage pruning substantially reduces the cost of one-time THC initialization and improves its apparent scaling. The initialization comprises construction of the AO collocation matrix $X_\mu^P$, Cholesky pruning of the dense parent grid, formation of the fitting quantities $S^{PQ}$ and $E^{PA}$, and solution of the metric equations to obtain $Z^{PQ}$.

Figure **5** compares three dense-grid initialization workflows for glycine oligomers. In workflow A, the unpruned `dftgrid 0` metric remains numerically rank deficient and $Z$ is therefore constructed using a GPU-resident eigendecomposition-based pseudoinverse. If using the unpruned DFT grid directly, the associated eigendecomposition workspace requirement for a matrix of size $N_{\text{pt}} \times N_{\text{pt}}$ grows rapidly with system size, reaching a representative 40 GiB capacity at only 30 atoms. Beyond this point, unpruned calculations can still be run with a host-resident pseudoinverse, but at substantially greater cost. For instance, initialization for $(\text{gly})_6$ took 2.2 h, dominated by the CPU eigendecomposition, and is excluded from the scaling fits.

Global Cholesky pruning reduces the grid dimension by approximately three- to fourfold and removes the near-null metric directions that make a pseudoinverse necessary for the unpruned metric. The resulting pruned metric can be treated with the substantially less expensive GPU LU solver. However, the strictly greedy global pruning step then dominates the initialization with a near-cubic apparent scaling over this series.

The two-stage local/global workflow reduces this bottleneck by compressing the candidate grid before the global factorization, allowing the panelized global algorithm to use larger panels without sacrificing stability. In the production protocol (C), for $(\text{gly})_3$, THC initialization takes only 0.9 s, compared with 17 s for the unpruned dense parent grid (A) and 2.9 s for global-only pruning (B). Across the paired systems, complete production initialization (C) is 6–26 times faster than the unpruned GPU-resident construction (A) (exact timings are reported in Table **S3**). These ratios reflect the combined effects of lowering the grid dimension, reducing the dense linear-algebra workspace, and replacing the eigen decomposition-based pseudoinverse with an LU solve.

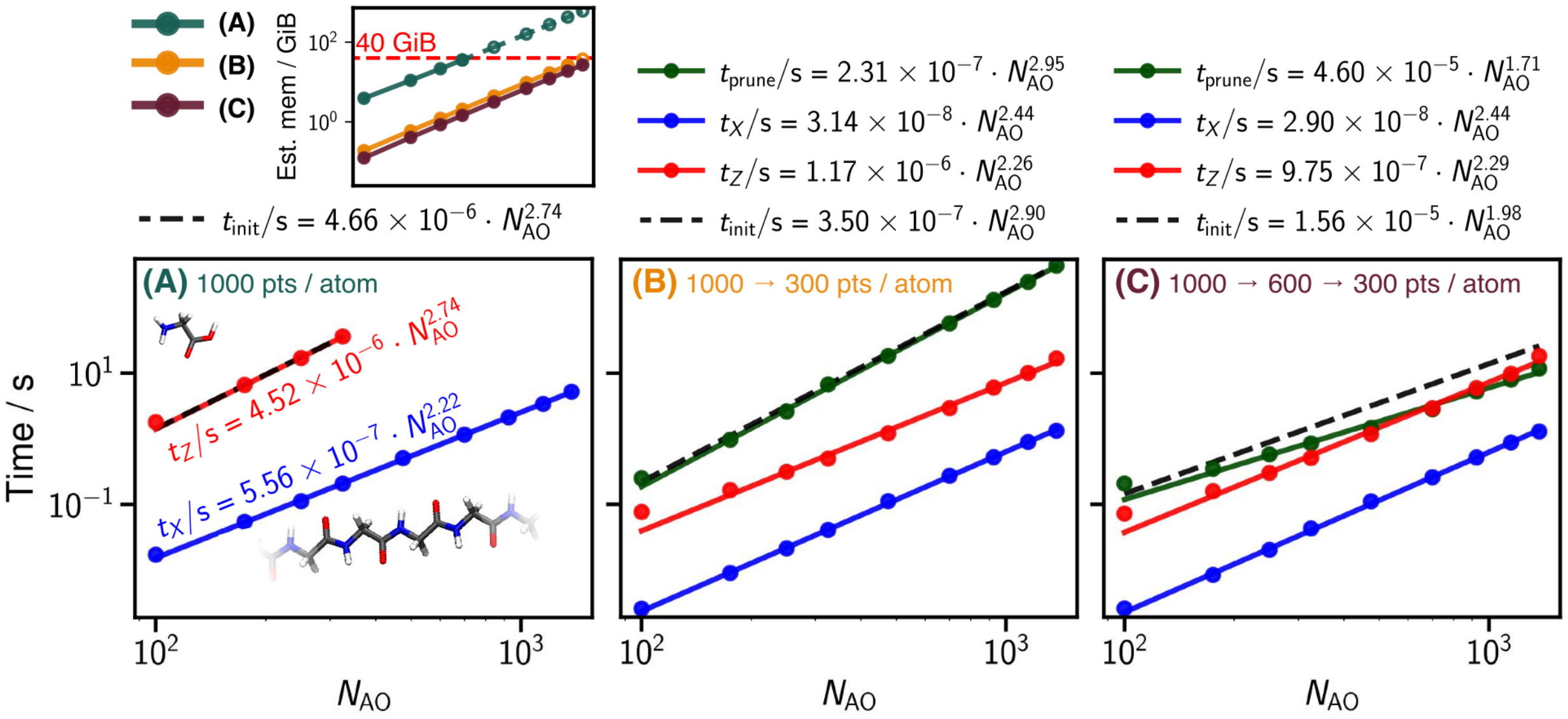

**Figure 5.** Initialization cost for THC construction using dense DFT parent grids for glycine oligomers in the cc-pVDZ/cc-pVDZ-RIFIT basis pair. Three workflows are compared: (A) the unpruned dense DFT grid, containing approximately 1000 points per atom; (B) global-only, strictly greedy ($b = 1$) Cholesky pruning with $\epsilon_{\text{global}} = 10^{-6}$, reducing the grid to 300 points per atom; and (C) the production setting: two-stage local/global Cholesky pruning with the same threshold $\epsilon_{\text{global}} = \epsilon_{\text{local}} = 10^{-6}$ and global panel size $b = 128$, reducing the grid to approximately 600 local candidates and finally to 300 points per atom. Timings are decomposed into AO collocation construction, $t_X$, $Z$-matrix construction, $t_Z$, Cholesky pruning, $t_{\text{prune}}$, and total initialization time, $t_{\text{init}}$. For workflows (B) and (C), $t_X$ is the collocation matrix rebuilt on the final grid (the parent-grid collocation matrix used to construct the metric panels is included in $t_{\text{prune}}$). For workflow (C), $t_{\text{prune}}$ includes both local pre-pruning and global panelized pruning. The top inset compares estimated memory requirements for the three workflows. The red dashed line indicates a representative 40 GiB device-memory threshold.

Over the full oligomer series, the production workflow scales as roughly $N_{\mathrm{AO}}^{2}$, against near-cubic for global-only pruning, and grid pruning and Z-matrix construction contribute comparably rather than one dominating.

### *5.5 End-to-end THC-RHF benchmarks*

RHF provides a stringent end-to-end test of the production protocol, probing both DF-level accuracy across a size series and the effect of the reduced grid on initialization and per-iteration SCF cost.

The thresholds of Section 5.1 were calibrated on recovered-ERI accuracy for a single small molecule. Repeating the scan in the RHF total energy for $(\mathrm{gly})_9$ recovers the same practical range (Figure **6**, left), confirming that the recovered-ERI criterion is a sufficient proxy for energy accuracy at a larger system size.

The R-DVR grids are compared at their tabulated sizes, since they carry no threshold that can be tightened. The basis-matched `cc-pVDZ-RDVR3` grid (about 100 points per atom) gives multi-kcal/mol errors and is omitted from the plot. Acceptable accuracy in this basis requires the denser `cc-pVTZ-RDVR3` grid (200 points per atom), optimized for a larger basis. That grid does stay below the DF–exact error, but the pruned `dftgrid 0` protocol lowers the error by a further order of magnitude at about 300 points per atom.

Across the series, the THC and DF total-energy errors relative to exact four-center RHF overlap on the scale of the DF–exact error itself (Figure **6**, middle), so the production THC approximation preserves DF-level accuracy as the system grows. Both are evaluated in the dSCF framework of Section 4. THC−DF errors computed with and without the density-difference correction are compared in Table **S2**. The correction reduces the magnitude of the THC–DF error but does not affect SCF convergence.

The right panel compares total RHF processing times for the production-pruned and unpruned `dftgrid 0` grids. Over the paired systems, the two converged in the same number of SCF iterations, and pruning reduced the total wall time by factors of 6–17 (Table **S3**). The production series shows an apparent quadratic scaling over this range.

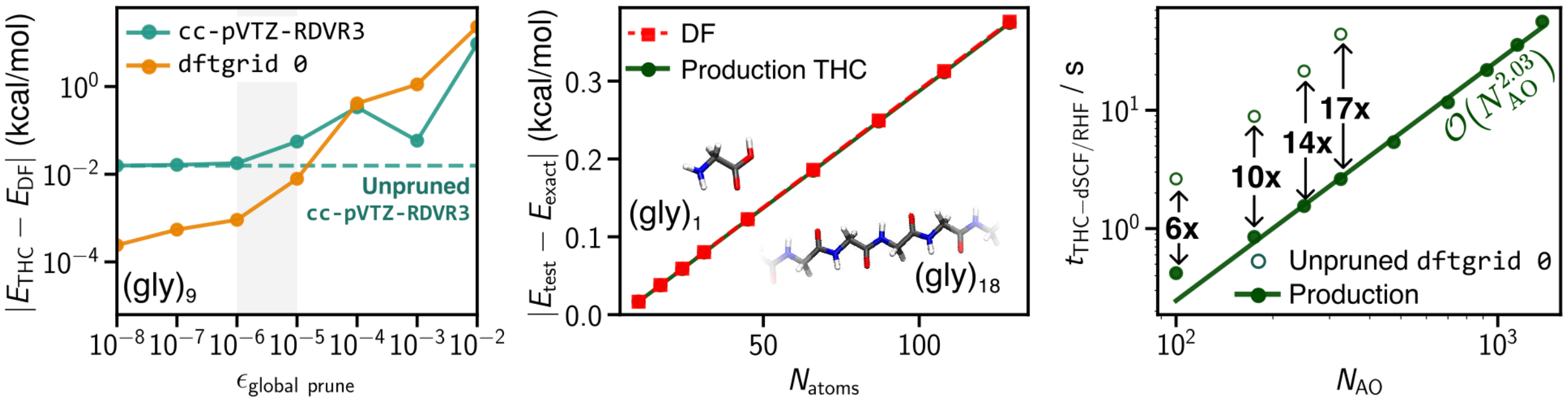

**Figure 6.** End-to-end RHF accuracy and performance for glycine oligomers in the cc-pVDZ/cc-pVDZ-RIFIT basis. Left: THC-RHF energy error relative to DF-RHF as a function of the global pruning threshold for $(gly)_9$. The unpruned `dftgrid 0` result is not shown because the fully GPU-resident construction exceeds the available device memory. The gray band marks the practical threshold range $10^{-6} \leq \epsilon_{\text{global}} \leq 10^{-5}$. Middle: production-setting THC and DF total-energy errors relative to exact four-center RHF. Right: total THC processing time, including THC initialization and the complete converged SCF calculation, for the production-pruned and unpruned `dftgrid 0` grids. Labels give rounded unpruned-to-production timing ratios (exact values are reported in Table **S3**).

To see how the reduced grid affects the iterative SCF cost, Figure **7** separately examines the average Coulomb and exchange build times with different ERI engines. Pruning reduces the average THC J-build time by factors of 2–5 and the K-build time by factors of 10–12 (Table **S3**). The larger exchange reductions follow from the grid-size dependence of the dense THC contractions: the present J build depends approximately linearly on $N_{\text{pt}}$, whereas the K build depends approximately quadratically. A three- to fourfold reduction in grid density is consistent with both sets of factors on that basis.

The THC J build lies below both exact and DF across the entire range. The THC K build lies below DF throughout and stays at or below exact four-center exchange across the tested series, but it scales more steeply than exact exchange, and the two fitted trends meet near the top of the tested range at about 1500 AO basis functions. Exchange remains the dominant per-iteration THC cost at the production grid density of about 300 points per atom. Both DF and THC exchange builds use the AO-density form with the density-difference matrix, making the comparison internally consistent but not necessarily optimal for DF (Section **S8**). This exchange timing also reflects the present dense THC-K implementation, which applies no spatial or pair screening to the retained-grid contractions. Incorporating sparsity-aware THC J/K builds is therefore a natural route to reduce the exchange cost but is outside the scope of the present grid-pruning study. Additional cc-pVTZ Coulomb- and exchange-build timings are provided in the Supporting Information (Figure **S9**).

RHF therefore serves here primarily as an accuracy and end-to-end validation of the pruning protocol. Initialization and dense exchange remain the dominant costs in the present implementation.

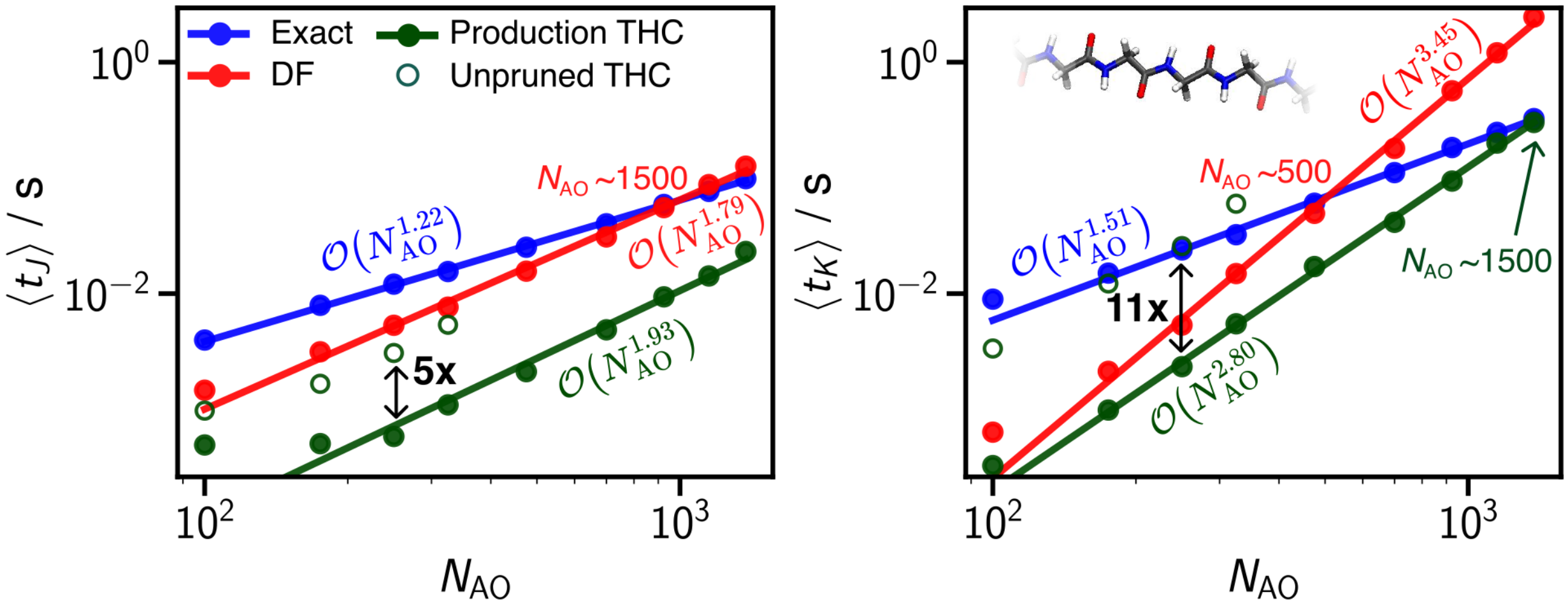

**Figure 7.** Per-iteration Coulomb (J, left) and exchange (K, right) build times for the glycine oligomer series in the cc-pVDZ/cc-pVDZ-RIFIT basis, comparing exact four-center, DF, production-pruned THC, and unpruned THC evaluations. Open markers denote the unpruned dense-grid THC calculations and are not included in scaling fits. Fitted K trends cross the exact-exchange trend near $N_{AO} \approx 500$ for DF and $N_{AO} \approx 1500$ for production-pruned THC.

### 5.6 *End-to-end THC-MP2 benchmarks*

All MP2 calculations in this section use the same exact RHF orbitals without a frozen-core approximation, and the reported errors refer only to the MP2 correlation energy. These benchmarks therefore isolate the THC approximation from differences in SCF convergence, density relaxation, or orbital response.

The left panel of Figure **8** shows the THC-MP2 correlation-energy error relative to DF-MP2 as a function of the global pruning threshold for the representative $(\text{gly})_9$ system. Over the practical threshold range, the `dftgrid 0` protocol gives substantially smaller errors than the legacy `cc-pVTZ-RDVR3` grid. At the production threshold, $\epsilon_{\text{global}} = 10^{-6}$, across the full glycine oligomer series shown in the middle panel, the production THC-MP2 and DF-MP2 correlation-energy errors relative to exact four-center MP2 remain close, indicating that the production-pruned representation retains near-DF accuracy as the system size increases.

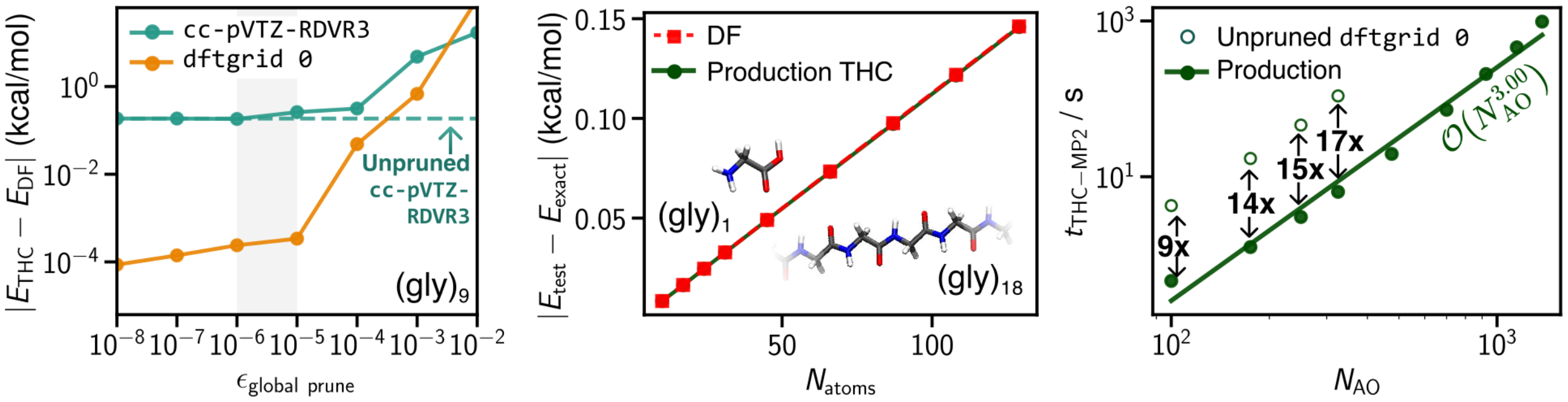

**Figure 8.** End-to-end THC-MP2 accuracy and performance for glycine oligomers in the cc-pVDZ/cc-pVDZ-RIFIT basis. Left: MP2 correlation-energy error relative to DF-MP2 as a function of the global pruning threshold for $(\text{gly})_9$. The unpruned `dftgrid 0` result is not shown because the fully GPU-resident construction exceeds the available device memory. The gray band marks the practical threshold range. Middle: production THC-MP2 and DF-MP2 correlation-energy errors relative to exact four-center MP2 for the glycine oligomer series. Right: total MP2 wall time as a function of $N_{AO}$. Timings include THC initialization and the MP2 correlation-energy evaluation but exclude the shared RHF calculation used to generate the orbitals. Labels give rounded unpruned-to-production timing ratios (exact values are reported in Table **S3**).

In the right panel, pruning reduces the total THC-MP2 processing time by factors of 9–17 (Table **S3**). The longer production series exhibits a cubic apparent scaling over the glycine oligomers. The paired timing reductions exceed the corresponding system-specific grid-reduction factors, broadly consistent with important contributions from contractions having stronger-than-linear dependence on the grid dimension. Because the parent- and retained-grid densities vary modestly among systems, and because the total timing combines several kernels with different dimensional dependences as well as THC initialization, these ratios should not be interpreted through a single system-independent grid-compression factor or assigned a unique power of $N_{pt}$. The MP2 speedups are nevertheless comparable to those for THC-RHF over the same paired range, showing that pruning substantially reduces total processing time for both self-consistent and correlated THC calculations.

# 6 Conclusions

We have presented a dense-grid LS-THC construction protocol that converts dense DFT-style quadrature grids into compact THC grids using two-stage local/global Cholesky pruning. Starting from dense DFT parent grids avoids basis-specific THC grid optimization, while pivoted-Cholesky selection in the AO-pair metric removes redundant points and improves the conditioning of the least-squares fit.

The key practical strategy is to separate grid pruning into a local candidate-reduction stage and a global final-selection stage. Strictly greedy local pruning removes redundancy within atom-centered grid blocks, reducing the candidate set passed to the memory-intensive global step. The subsequent panelized global Cholesky pruning then applies a common molecular-global residual criterion to select the final grid. This local/global strategy lowers memory use, improves panel-size stability, and makes dense DFT parent grids practical for THC construction.

Recovered-ERI, RHF, and MP2 benchmarks support a simple production protocol based on the `dftgrid 0` parent grid, equal local and global pruning thresholds, and GPU LU-based Z-matrix construction. Pruning improves both the dimension and numerical conditioning of the THC fit: the unpruned `dftgrid 0` metrics require an eigendecomposition-based pseudoinverse, whereas metrics pruned at the production threshold can be treated with a direct GPU LU solve.

A single threshold serves all the basis sets tested. For cc-pVDZ, the protocol reduces the grid from roughly 1000 to about 300 points per atom. Larger AO bases retain more points, as expected from the increased rank of the AO-pair collocation space, but the same parent-grid family and pruning workflow retain near-unpruned recovered-ERI accuracy throughout. The legacy R-DVR grids, by contrast, are optimized for specific element and basis-set combinations, and the basis-matched grid does not reach DF-level accuracy for RHF.

The same final grids serve both self-consistent and correlated calculations, retaining near-DF accuracy while reducing total THC-RHF and THC-MP2 processing times by factors of approximately 6–17 and 9–17. These benchmarks quantify the effect of pruning within the present implementation rather than establishing broad competitiveness against optimized exact or DF methods. The component Coulomb and exchange timings locate the remaining cost: exchange dominates the per-iteration work at the production grid density. Sparsity-aware THC J/K builds are therefore the natural next step, acting on that cost rather than on the grid construction addressed here. Because the protocol acts only on the grid and is independent of the downstream contractions, it should transfer to other THC-based methods.

## Supporting Information

Parent-grid construction details for the dense DFT quadrature grids and the R-DVR grids; pseudocode and low-level details for the two-stage Cholesky pruning kernel; local-only pruning tests, scans of the local/global threshold ratio $\epsilon_{\text{local}}/\epsilon_{\text{global}}$ at fixed $\epsilon_{\text{global}} = 10^{-6}$, point-set overlap diagnostics between global-only and local/global pruning; comparisons of recovered-ERI RMSD for parent grids denser than `dftgrid 0`; comparison with NNLS-reweighted grids; solver comparisons (LU, QR, and pseudoinverse) and additional numerical checks for the $Z$-matrix construction; paired grid-density and timing comparisons for THC initialization, Coulomb and exchange builds, RHF, and MP2; Coulomb- and exchange-build comparisons in the cc-pVTZ basis; details of the density-difference K-build used for the DF and THC comparisons (PDF).

Molecular geometries, calculation inputs, numerical data, plotting and analysis scripts, and rendered figures underlying the main text (Figures 1–8) and Supporting Information (Figures S1–S9) are available in the associated Zenodo archive (10.5281/zenodo.21301440).

## Author Contributions

The manuscript was written through contributions of all authors. All authors have given approval to the final version of the manuscript.

## Notes

TJM is a founder of PetaChem, LLC.

## Acknowledgements

This work was supported by the AMOS program of the U. S. Department of Energy, Office of Science, Basic Energy Sciences, Chemical Sciences and Biosciences Division. AEHB acknowledges financial support from the Novo Nordisk Foundation under grant reference number NNF24OC0089345.

## References

(1) Almlöf, J.; Faegri, K.; Korsell, K. Principles for a direct SCF approach to LCAO–MO ab-initio calculations. *J. Comput. Chem.* **1982**, *3* (3). DOI: 10.1002/jcc.540030314.

(2) Häser, M.; Ahlrichs, R. Improvements on the direct SCF method. *J. Comput. Chem.* **1989**, *10* (1). DOI: 10.1002/jcc.540100111.

(3) White, C. A.; Johnson, B. G.; Gill, P. M. W.; Head-Gordon, M. The continuous fast multipole method. *Chem. Phys. Lett.* **1994**, *230* (1-2). DOI: 10.1016/0009-2614(94)01128-1.

(4) Shao, Y.; Head-Gordon, M. An improved J matrix engine for density functional theory calculations. *Chem. Phys. Lett.* **2000**, *323* (5-6). DOI: 10.1016/S0009-2614(00)00524-8.

(5) Ochsenfeld, C.; White, C. A.; Head-Gordon, M. Linear and sublinear scaling formation of Hartree–Fock-type exchange matrices. *J. Chem. Phys.* **1998**, *109* (5). DOI: 10.1063/1.476741.

(6) Schwegler, E.; Challacombe, M. Linear scaling computation of the Hartree–Fock exchange matrix. *J. Chem. Phys.* **1996**, *105* (7). DOI: 10.1063/1.472135.

(7) Schwegler, E.; Challacombe, M.; Head-Gordon, M. Linear scaling computation of the Fock matrix. II. Rigorous bounds on exchange integrals and incremental Fock build. *J. Chem. Phys.* **1997**, *106* (23). DOI: 10.1063/1.473833.

(8) Ufimtsev, I. S.; Martínez, T. J. Quantum Chemistry on Graphical Processing Units. 2. Direct Self-Consistent-Field Implementation. *J. Chem. Theory Comput.* **2009**, *5* (4), 1004-1015. DOI: 10.1021/ct800526s.

(9) Kussmann, J.; Ochsenfeld, C. Preselective Screening for Linear-Scaling Exact Exchange-Gradient Calculations for Graphics Processing Units and General Strong-Scaling Massively Parallel Calculations. *J. Chem. Theory Comput.* **2015**, *11* (3), 918-922. DOI: 10.1021/ct501189u.

(10) Wang, Y.; Hait, D.; Johnson, K. G.; Fajen, O. J.; Zhang, J. H.; Guerrero, R. D.; Martínez, T. J. Extending GPU-accelerated Gaussian integrals in the TeraChem software package to f type orbitals: Implementation and applications. *J. Chem. Phys.* **2024**, *161* (17). DOI: 10.1063/5.0233523.

(11) Vahtras, O.; Almlöf, J.; Feyereisen, M. W. Integral approximations for LCAO-SCF calculations. *Chem. Phys. Lett.* **1993**, *213* (5-6). DOI: 10.1016/0009-2614(93)89151-7.

(12) Weigend, F. A fully direct RI-HF algorithm: Implementation, optimised auxiliary basis sets, demonstration of accuracy and efficiency. *Phys. Chem. Chem. Phys.* **2002**, *4* (18). DOI: 10.1039/B204199P.

(13) Whitten, J. L. Coulombic potential energy integrals and approximations. *J. Chem. Phys.* **1973**, *58* (10). DOI: 10.1063/1.1679012.

(14) Koch, H.; Sánchez de Merás, A.; Pedersen, T. B. Reduced scaling in electronic structure calculations using Cholesky decompositions. *J. Chem. Phys.* **2003**, *118* (21). DOI: 10.1063/1.1578621.

(15) Beebe, N. H. F.; Linderberg, J. Simplifications in the generation and transformation of two-electron integrals in molecular calculations. *Int. J. Quantum Chem.* **1977**, *12* (4). DOI: 10.1002/qua.560120408.

(16) Greeley, B. H.; Russo, T. V.; Mainz, D. T.; Friesner, R. A.; Langlois, J. M.; Goddard, W. A.; Donnelly, R. E.; Ringnalda, M. N. New pseudospectral algorithms for electronic structure calculations: Length scale separation and analytical two-electron integral corrections. *J. Chem. Phys.* **1994**, *101* (5). DOI: 10.1063/1.467520.

(17) Friesner, R. A. Solution of self-consistent field electronic structure equations by a pseudospectral method. *Chem. Phys. Lett.* **1985**, *116* (1). DOI: 10.1016/0009-2614(85)80121-4.

(18) Neese, F.; Wennmohs, F.; Hansen, A.; Becker, U. Efficient, approximate and parallel Hartree–Fock and hybrid DFT calculations. A ‘chain-of-spheres’ algorithm for the Hartree–Fock exchange. *Chem. Phys.* **2009**, *356* (1-3). DOI: 10.1016/j.chemphys.2008.10.036.

(19) Martínez, T. J.; Carter, E. A. Pseudospectral multireference single and double excitation configuration interaction. *J. Chem. Phys.* **1995**, *102* (19). DOI: 10.1063/1.469088.

(20) Martínez, T. J.; Carter, E. A. PSEUDOSPECTRAL METHODS APPLIED TO THE ELECTRON CORRELATION PROBLEM. *Modern Electronic Structure Theory* **1995**. DOI: 10.1142/9789812832115_0006.

(21) Helmich-Paris, B.; de Souza, B.; Neese, F.; Izsák, R. An improved chain of spheres for exchange algorithm. *J. Chem. Phys.* **2021**, *155* (10). DOI: 10.1063/5.0058766.

(22) Izsák, R.; Neese, F. An overlap fitted chain of spheres exchange method. *J. Chem. Phys.* **2011**, *135* (14). DOI: 10.1063/1.3646921.

(23) Hohenstein, E. G.; Parrish, R. M.; Martínez, T. J. Tensor hypercontraction density fitting. I. Quartic scaling second- and third-order Møller-Plesset perturbation theory. *J. Chem. Phys.* **2012**, *137* (4). DOI: 10.1063/1.4732310.

(24) Parrish, R. M.; Hohenstein, E. G.; Martínez, T. J.; Sherrill, C. D. Tensor hypercontraction. II. Least-squares renormalization. *J. Chem. Phys.* **2012**, *137* (22). DOI: 10.1063/1.4768233.

(25) Hohenstein, E. G.; Parrish, R. M.; Sherrill, C. D.; Martínez, T. J. Communication: Tensor hypercontraction. III. Least-squares tensor hypercontraction for the determination of correlated wavefunctions. *J. Chem. Phys.* **2012**, *137* (22). DOI: 10.1063/1.4768241.

(26) Song, C.; Martínez, T. J. Atomic orbital-based SOS-MP2 with tensor hypercontraction. I. GPU-based tensor construction and exploiting sparsity. *J. Chem. Phys.* **2016**, *144* (17). DOI: 10.1063/1.4948438.

(27) Song, C.; Martínez, T. J. Atomic orbital-based SOS-MP2 with tensor hypercontraction. II. Local tensor hypercontraction. *J. Chem. Phys.* **2017**, *146* (3). DOI: 10.1063/1.4973840.

(28) Song, C.; Martínez, T. J. Analytical gradients for tensor hyper-contracted MP2 and SOS-MP2 on graphical processing units. *J. Chem. Phys.* **2017**, *147* (16). DOI: 10.1063/1.4997997.

(29) Bangerter, F. H.; Glasbrenner, M.; Ochsenfeld, C. Low-Scaling Tensor Hypercontraction in the Cholesky Molecular Orbital Basis Applied to Second-Order Møller–Plesset Perturbation Theory. *J. Chem. Theory Comput.* **2020**, *17* (1). DOI: 10.1021/acs.jctc.0c00934.

(30) Song, C.; Martínez, T. J. Reduced scaling CASPT2 using supporting subspaces and tensor hyper-contraction. *J. Chem. Phys.* **2018**, *149* (4). DOI: 10.1063/1.5037283.

(31) Song, C.; Martínez, T. J.; Neaton, J. B. A diagrammatic approach for automatically deriving analytical gradients of tensor hyper-contracted electronic structure methods. *J. Chem. Phys.* **2021**, *155* (2). DOI: 10.1063/5.0055914.

(32) Hohenstein, E. G.; Kokkila, S. I. L.; Parrish, R. M.; Martínez, T. J. Tensor Hypercontraction Equation-of-Motion Second-Order Approximate Coupled Cluster: Electronic Excitation Energies in O(N4) Time. *J. Phys. Chem. B* **2013**, *117* (42). DOI: 10.1021/jp4021905.

(33) Hohenstein, E. G.; Kokkila, S. I. L.; Parrish, R. M.; Martínez, T. J. Quartic scaling second-order approximate coupled cluster singles and doubles via tensor hypercontraction: THC-CC2. *J. Chem. Phys.* **2013**, *138* (12). DOI: 10.1063/1.4795514.

(34) Parrish, R. M.; Sherrill, C. D.; Hohenstein, E. G.; Kokkila, S. I. L.; Martínez, T. J. Communication: Acceleration of coupled cluster singles and doubles via orbital-weighted least-squares tensor hypercontraction. *J. Chem. Phys.* **2014**, *140* (18). DOI: 10.1063/1.4876016.

(35) Hillers-Bendtsen, A. E.; Mikkelsen, K. V.; Martínez, T. J. Tensor Hypercontraction of Cluster Perturbation Theory: Quartic Scaling Perturbation Series for the Coupled Cluster Singles and Doubles Ground-State Energies. *J. Chem. Theory Comput.* **2024**, *20* (5). DOI: 10.1021/acs.jctc.3c01038.

(36) Parrish, R. M.; Hohenstein, E. G.; Schunck, N. F.; Sherrill, C. D.; Martínez, T. J. Exact Tensor Hypercontraction: A Universal Technique for the Resolution of Matrix Elements of Local Finite-Range *N*-Body Potentials in Many-Body Quantum Problems. *Phys. Rev. Lett.* **2013**, *111* (13). DOI: 10.1103/PhysRevLett.111.132505.

(37) Hillers-Bendtsen, A. E.; Martínez, T. J. Lowering the Scaling of Self-Consistent Field Methods by Combining Tensor Hypercontraction and a Density Difference Ansatz. *J. Phys. Chem. Lett.* **2025**, *16* (19). DOI: 10.1021/acs.jpclett.5c00405.

(38) Hillers-Bendtsen, A. E.; Martínez, T. J. Accelerating Hartree–Fock and Density Functional Theory Calculations Using Tensor Hypercontraction. *J. Chem. Theory Comput.* **2025**, *21* (22). DOI: 10.1021/acs.jctc.5c01421.

(39) Parrish, R. M.; Hohenstein, E. G.; Martínez, T. J.; Sherrill, C. D. Discrete variable representation in electronic structure theory: Quadrature grids for least-squares tensor hypercontraction. *J. Chem. Phys.* **2013**, *138* (19). DOI: 10.1063/1.4802773.

(40) Schumacher, S. I. L. K.; Hohenstein, E. G.; Parrish, R. M.; Wang, L.-P.; Martínez, T. J. Tensor Hypercontraction Second-Order Møller–Plesset Perturbation Theory: Grid Optimization and Reaction Energies. *J. Chem. Theory Comput.* **2015**, *11* (7). DOI: 10.1021/acs.jctc.5b00272.

(41) Becke, A. D. A multicenter numerical integration scheme for polyatomic molecules. *J. Chem. Phys.* **1988**, *88* (4). DOI: 10.1063/1.454033.

(42) Chien, S.-H.; Gill, P. M. W. SG-0: A small standard grid for DFT quadrature on large systems. *J. Comput. Chem.* **2006**, *27* (6). DOI: 10.1002/jcc.20383.

(43) Lu, J.; Ying, L. Compression of the electron repulsion integral tensor in tensor hypercontraction format with cubic scaling cost. *J. Comput. Phys.* **2015**, *302*. DOI: 10.1016/j.jcp.2015.09.014.

(44) Lee, J.; Lin, L.; Head-Gordon, M. Systematically Improvable Tensor Hypercontraction: Interpolative Separable Density-Fitting for Molecules Applied to Exact Exchange, Second- and Third-Order Møller–Plesset Perturbation Theory. *J. Chem. Theory Comput.* **2019**, *16* (1). DOI: 10.1021/acs.jctc.9b00820.

(45) Dong, K.; Hu, W.; Lin, L. Interpolative Separable Density Fitting through Centroidal Voronoi Tessellation with Applications to Hybrid Functional Electronic Structure Calculations. *J. Chem. Theory Comput.* **2018**, *14* (3). DOI: 10.1021/acs.jctc.7b01113.

(46) Qin, X.; Li, J.; Hu, W.; Yang, J. Machine Learning K-Means Clustering Algorithm for Interpolative Separable Density Fitting to Accelerate Hybrid Functional Calculations with Numerical Atomic Orbitals. *J. Phys. Chem. A* **2020**, *124* (48). DOI: 10.1021/acs.jpca.0c06019.

(47) Li, J.; Yang, L.; Wan, L.; Hu, W.; Yang, J. Machine Learning K-Means Clustering in Interpolative Separable Density Fitting Algorithm: Advancing Accurate and Efficient Cubic-Scaling Density Functional Perturbation Theory Calculations within Plane Waves. *J. Phys. Chem. A* **2024**, *128* (10). DOI: 10.1021/acs.jpca.3c07159.

(48) Matthews, D. A. A critical analysis of least-squares tensor hypercontraction applied to MP3. *J. Chem. Phys.* **2021**, *154* (13). DOI: 10.1063/5.0038764.

(49) Matthews, D. A. Improved Grid Optimization and Fitting in Least Squares Tensor Hypercontraction. *J. Chem. Theory Comput.* **2020**, *16* (3). DOI: 10.1021/acs.jctc.9b01205.

(50) Zhang, Y.; Xiong, X.; Wu, W.; Su, P. Block tensor decomposition: A dual-grid scheme with a formal O(N3) scale for THC decomposition of molecular systems. *J. Chem. Phys.* **2025**, *163* (17), 174109. DOI: 10.1063/5.0289370.

(51) Hillers-Bendtsen, A. E.; Lu, L.; Martínez, T. J. Non-Negative Least Squares Reweighting and Pruning of Quadrature Grids for Tensor Hypercontraction. *J. Chem. Theory Comput.* **2026**, *22* (15), 7657-7666. DOI: 10.1021/acs.jctc.6c00664.

(52) Paulicks, N.; Tölle, J. Benchmarking Least-Squares Tensor Hypercontraction Techniques for Molecular Systems. *arXiv [physics.chem-ph]* **2026**. DOI: 10.48550/arXiv.2608.17885.

(53) Folkestad, S. D.; Kjønstad, E. F.; Koch, H. An efficient algorithm for Cholesky decomposition of electron repulsion integrals. *J. Chem. Phys.* **2019**, *150* (19), 194112. DOI: 10.1063/1.5083802.

(54) Seritan, S.; Bannwarth, C.; Fales, B. S.; Hohenstein, E. G.; Isborn, C. M.; Kokkila-Schumacher, S. I. L.; Li, X.; Liu, F.; Luehr, N.; Snyder, J. W.; et al. TeraChem: A graphical processing unit-accelerated electronic structure package for large-scale ab initio molecular dynamics. *Wiley Interdiscip. Rev.:Comput. Mol. Sci.* **2021**, *11* (2). DOI: 10.1002/wcms.1494.

(55) Ufimtsev, I. S.; Martínez, T. J. Quantum Chemistry on Graphical Processing Units. 1. Strategies for Two-Electron Integral Evaluation. *J. Chem. Theory Comput.* **2008**, *4* (2), 222-231. DOI: 10.1021/ct700268.

(56) Ufimtsev, I. S.; Martínez, T. J. Quantum Chemistry on Graphical Processing Units. 3. Analytical Energy Gradients, Geometry Optimization, and First Principles Molecular Dynamics. *J. Chem. Theory Comput.* **2009**, *5* (10). DOI: 10.1021/ct9003004.

(57) Zhang, J. H.; Wang, R.; Hillers-Bendtsen, A. E.; Martínez, T. J. libterachem.py: Modular development of electronic structure methods with graphical processing units. *arXiv [physics.chem-ph]* **2026**. DOI: 10.48550/arXiv.2610.02540.

(58) Dunning, T. H. Gaussian basis sets for use in correlated molecular calculations. I. The atoms boron through neon and hydrogen. *J. Chem. Phys.* **1989**, *90* (2). DOI: 10.1063/1.456153.

(59) Weigend, F. Hartree–Fock exchange fitting basis sets for H to Rn †. *J. Comput. Chem.* **2008**, *29* (2). DOI: 10.1002/jcc.20702.

(60) Parrish, R. M.; Liu, F.; Martínez, T. J. Communication: A difference density picture for the self-consistent field ansatz. *J. Chem. Phys.* **2016**, *144* (13). DOI: 10.1063/1.4945277.

# TOC GRAPHIC

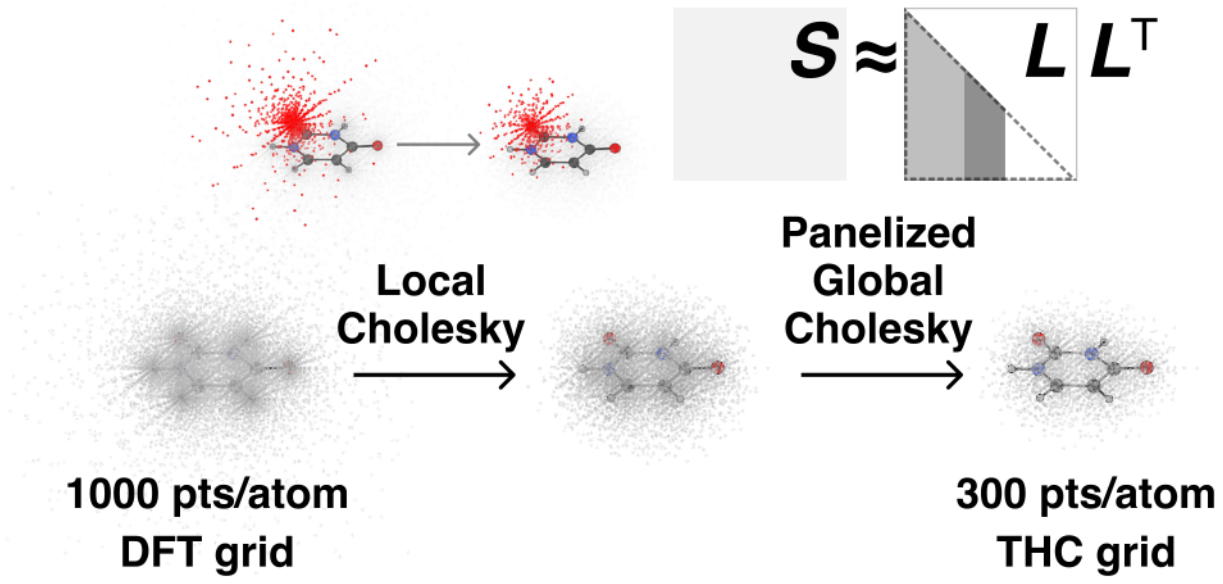

$S \approx L L^T$
Local Cholesky
Panelized Global Cholesky
1000 pts/atom DFT grid
300 pts/atom THC grid